\documentclass[11pt,letterpaper]{article}

\usepackage[T1]{fontenc}
\usepackage{lmodern}
\usepackage[margin=1in]{geometry}
\usepackage{amsmath,amsfonts,amssymb}
\usepackage{graphicx}
\usepackage{booktabs}
\usepackage[numbers,sort&compress]{natbib}
\usepackage[hidelinks]{hyperref}

\title{A Discrete-Continuous Mixture Formulation for Diffusion-Based Probabilistic Forecasting of Photovoltaic Power}
\author{Krzysztof Siwek\\
  \small Warsaw University of Technology, Warsaw, Poland\\
  \small \href{mailto:krzysztof.siwek@pw.edu.pl}{krzysztof.siwek@pw.edu.pl}\\
  \small \href{https://orcid.org/0000-0003-2642-2319}{ORCID: 0000-0003-2642-2319}}
\date{}

\begin{document}

\maketitle

\begin{abstract}
Diffusion models for probabilistic photovoltaic power forecasting typically retain the unbounded formulation inherited from image generation, in which both the forward and reverse processes operate over the entire real line. But solar generation is constrained between zero and nameplate capacity, and in the dataset used here, it remains exactly at zero for 43 to 45 percent of hourly observations. When evaluated on 2 years of hourly data from three GEFCom2014 plants, conditioned on archived numerical weather predictions, the standard unbounded model places 27-32\% of its predictive samples below zero.
This paper replaces that approach with a discrete-continuous mixture instead. A classifier estimates the probability of zero generation at each lead time, and a diffusion model applied to a logit-transformed variable, trained with a masked loss, describes the output when it is positive. The mixture achieves the lowest continuous ranked probability score at all three plants, improving over the unbounded model by 11-14\% and over the best of four benchmark methods by 13-20\%. 
Two additional experiments test how far the results generalize. An attention network, with 66 times as many parameters, narrows the score gap but does not reduce the share of physically impossible samples. On a second, independent dataset of 10 Chinese stations at a different temporal resolution (PVOD Database), the performance near the boundary reproduces exactly, although the relative ranking of the formulations does not carry over.
\end{abstract}


\section{Introduction}
\label{sec:intro}

Short-term forecasts of photovoltaic power serve several purposes: they help size operating reserves, guide trades on intraday electricity markets, and inform plant operation schedules. In all these use cases, the cost of an error is neither symmetric nor proportional to the magnitude of the mistake. A single point forecast simply does not capture what matters. Instead, operators need a predictive distribution, a full statement of how likely each possible generation level is \cite{gneiting2014}. The solar forecasting literature has embraced this view, covering approaches ranging from post-processing of numerical weather predictions and analog ensembles to various machine learning techniques \cite{antonanzas2016}.

Denoising diffusion models \cite{ho2020} have recently entered this space, after being adapted from image generation to handle sequential data \cite{rasul2021,tashiro2021,alcaraz2023}. Several published works now apply them to electricity demand \cite{wang2023diffload}, electric vehicle charging loads \cite{li2024diffplf}, net load in systems with high renewable penetration \cite{huang2025netload}, synthetic energy time series generation \cite{lin2025energydiff}, and even very short-term forecasting from sky images \cite{huang2026pvmm}.

But all these applications carry over an assumption from the image domain that rarely gets questioned: the forward diffusion process adds Gaussian noise across the entire real line, and the reverse process returns samples from an unbounded distribution. Solar power does not behave that way. Generation cannot go below zero, nor can it exceed the plant's nameplate capacity. And unlike wind, it sits at its lower limit for roughly half the day. A model defined on the whole real line will inevitably assign some probability to negative values, and it has no natural way to represent a probability mass concentrated precisely at zero.

Outside the diffusion literature, this problem already has a well-established solution. One line of work describes very short-term wind power as a mixture of discrete and continuous components, using generalized logit-normal densities with explicit probability masses at both boundaries, and shows that this outperforms densities that ignore the limits \cite{pinson2012}. Censored regression offers a similar path \cite{messner2014,thorarinsdottir2010}, and both approaches trace back to earlier work on limited dependent variables \cite{tobin1958}. The broader idea of separating the occurrence of an event from its magnitude goes back even further \cite{cragg1971}.

This paper extends the established treatment to the conditional diffusion framework for probabilistic solar power forecasting and makes six contributions. It quantifies the scale of the problem for the first time in this setting, using two years of data from three solar plants. It proposes a mixture formulation that respects the physical limits by construction, rather than by clipping forecasts after the fact. It compares that formulation against four established methods, none of which require deep learning, alongside the unbounded diffusion model it is meant to replace. It identifies a flaw in the variance schedule that affects not only their own setup but also any configuration using similar parameter choices, including those reported in other studies. It checks whether the advantage persists when the small network used throughout is replaced by a substantially larger one, which is based on the attention architecture. Finally, it tests the same formulation on a second, independent dataset of ten stations in China, at a different temporal resolution and under a different climate.

\section{Related work}
\label{sec:related}

\subsection{Forecasting bounded renewable generation}

One approach divides photovoltaic output by a clear-sky model before fitting autoregressive models \cite{bacher2009}. This handles the daily rise and fall of available sunlight, but does not constrain the range the predictive distribution can occupy. Another line of work tackles that range directly for wind power, placing explicit probability masses at zero and at rated capacity around a generalized logit-normal density \cite{pinson2012}. Similar results have been obtained through censored regression applied after an inverse power curve transform \cite{messner2014}, and by fitting censored regression with a varying spread within an ensemble post-processing framework \cite{thorarinsdottir2010}. Nonparametric predictive densities for solar power have also been developed with attention to the same boundary behavior \cite{golestaneh2016}.

Methods that do not depend on generative modeling remain competitive and serve as benchmarks here. These include ensemble model output statistics \cite{gneiting2005emos}, Bayesian model averaging \cite{raftery2005bma}, analog ensembles for solar power \cite{alessandrini2015}, quantile regression \cite{koenker1978}, quantile regression forests \cite{meinshausen2006}, and normalizing flows for generating energy scenarios \cite{dumas2022flows}. The GEFCom2014 competition brought together much of this work and established the evaluation conventions that are followed below \cite{hong2016}.

\subsection{Diffusion models and their continuous time form}

Denoising diffusion models \cite{ho2020} and score-based generative models \cite{song2019} have been shown to be two perspectives on the same underlying framework, both corresponding to discretizations of stochastic differential equations, with the formulation in \cite{ho2020} matching a variance preserving equation \cite{song2021sde}. The model used here follows one such discretization. This perspective also clarifies why the transform introduced in Section~\ref{sec:method} is a modest adjustment rather than an entirely new model, since rescaling the state variable in a monotone fashion amounts to a change of variables in the underlying equation. Later work improved the noise schedules \cite{nichol2021} and made sampling more efficient \cite{song2021ddim}.

For sequential data, several adaptations exist. One approach pairs an autoregressive encoder with a diffusion decoder \cite{rasul2021}; another replaces the autoregressive rollout with a fully conditioned denoiser \cite{tashiro2021}; and structured state-space networks have been used to handle long sequences more efficiently \cite{alcaraz2023}. A recent survey identifies energy as an established application area for these methods \cite{yang2025survey}. Within that area, the models cited in Section~\ref{sec:intro} all operate on unbounded variables, including the scenario generation study in \cite{capel2022}.

\section{Problem statement}
\label{sec:problem}

Let $\{y_t\}$ denote the plant's power output measured at hourly intervals, and let $\{\mathbf{z}_t\}$ represent the corresponding weather variables recorded at the same times. The objective is to characterize the joint distribution of the next $K=4$ hours, conditional on the preceding $H=8$ hours and the weather data, both of which are encoded in a vector $\mathbf{C}_t$.

\begin{equation}
p\!\left(\mathbf{y}^{\mathrm{fut}}_t \mid \mathbf{C}_t\right), \qquad
\mathbf{y}^{\mathrm{fut}}_t = (y_{t+1}, \dots, y_{t+K}).
\label{eq:task}
\end{equation}

Two constraints on $y_t$ limit the kinds of distributions that are appropriate. Power is restricted on both sides,

\begin{equation}
0 \le y_t \le P_{\mathrm{cap}},
\label{eq:bounds}
\end{equation}

and a fixed proportion of the probability mass lies exactly at the lower bound,

\begin{equation}
\Pr\!\left(y_t = 0\right) = \pi_0 > 0,
\label{eq:atom}
\end{equation}

due to nighttime and to periods when generation is completely curtailed. In the dataset used here, $\pi_0$ ranges from 0.431 to 0.451 across the three plants. This is not a minor effect at the boundary of the distribution; it is actually one of its dominant characteristics. A distribution that is continuous over the entire real line can satisfy neither \eqref{eq:bounds} nor \eqref{eq:atom}.

The conditioning vector $\mathbf{C}_t \in \mathbb{R}^{16}$ contains the most recent power reading and its average over the history window, the latest surface solar radiation value and its mean, the current temperature and cloud cover, predicted radiation and temperature for each of the four lead hours, and a sine-cosine encoding of the time of day. The forecasted values come from a numerical weather prediction system, not from direct measurements, so there is no implicit assumption that future weather conditions are known.

\section{Method}
\label{sec:method}

\subsection{The unbounded model used as a reference}

The standard approach applies the forward process directly to the scaled target. Let $\mathbf{y}_0$ denote the normalised future trajectory and $\{\beta_s\}_{s=1}^{S}$ denote a variance schedule,

\begin{equation}
q(\mathbf{y}_s \mid \mathbf{y}_{s-1}) = \mathcal{N}\!\left(\mathbf{y}_s; \sqrt{1-\beta_s}\,\mathbf{y}_{s-1}, \beta_s \mathbf{I}\right),
\label{eq:forward}
\end{equation}

which admits a closed-form expression $q(\mathbf{y}_s \mid \mathbf{y}_0) = \mathcal{N}(\mathbf{y}_s; \sqrt{\bar{\alpha}_s}\,\mathbf{y}_0, (1-\bar{\alpha}_s)\mathbf{I})$, where $\alpha_s = 1-\beta_s$ and $\bar{\alpha}_s = \prod_{u \le s}\alpha_u$. A network $\boldsymbol{\epsilon}_\theta$ is trained to predict the added noise,

\begin{equation}
\mathcal{L}(\theta) = \mathbb{E}_{s, \mathbf{y}_0, \boldsymbol{\epsilon}}
\left[\left\| \boldsymbol{\epsilon} - \boldsymbol{\epsilon}_\theta(\mathbf{y}_s, s, \mathbf{C}_t) \right\|^2\right],
\label{eq:loss}
\end{equation}

and sampling proceeds by running the reverse chain starting from $\mathbf{y}_S \sim \mathcal{N}(0,\mathbf{I})$. Every step in this formulation operates on $\mathbb{R}^K$, so the final draw is unbounded.

\subsection{A mixture of a discrete part and a continuous part}

The proposed formulation separates the probability mass at the bound from the density above it, following the approach in \cite{pinson2012} and the two-part model in \cite{cragg1971}. The predictive distribution then takes the form

\begin{equation}
p(y \mid \mathbf{C}) = \pi_0(\mathbf{C})\,\delta_0(y) + \left(1 - \pi_0(\mathbf{C})\right) f(y \mid y > 0, \mathbf{C}),
\label{eq:mixture}
\end{equation}

where $\delta_0$ places probability exactly at zero. A separate gradient boosted classifier is trained for each lead time to provide $\pi_0(\mathbf{C})$. The density $f$ is obtained from a diffusion model that operates on a transformed variable rather than on power directly. With $u = y / P_{\mathrm{cap}}$, the transform first shifts the value slightly inward from the boundaries of the unit interval and then applies a generalized logit,

\begin{equation}
\tilde{u} = \varepsilon + (1 - 2\varepsilon)\,u, \qquad
\xi = \log \frac{\tilde{u}^{\nu}}{1 - \tilde{u}^{\nu}},
\label{eq:logit}
\end{equation}

where $\varepsilon$ keeps $\tilde{u}$ away from the endpoints to ensure $\xi$ remains finite, and $\nu$ controls the region along the range where the model has the highest resolution. Sampling proceeds by reversing \eqref{eq:logit},

\begin{equation}
\hat{y} = P_{\mathrm{cap}} \cdot \frac{\sigma(\hat{\xi})^{1/\nu} - \varepsilon}{1 - 2\varepsilon}, \qquad
\sigma(x) = \frac{1}{1 + e^{-x}},
\label{eq:invlogit}
\end{equation}

so any real $\hat{\xi}$ maps back into $[0, P_{\mathrm{cap}}]$. The bound is enforced by the shape of the transform itself, not by clipping out-of-range draws after the fact, and this distinction is important for the propriety of the resulting distribution.

The continuous component is trained using a loss that excludes zero observations. Let $m_{t,k} \in \{0,1\}$ be an indicator that takes the value one when the observation at lead time $k$ is strictly positive,

\begin{equation}
\mathcal{L}_{\mathrm{mask}}(\theta) = \mathbb{E}_{s, \boldsymbol{\xi}_0, \boldsymbol{\epsilon}}
\left[\frac{\sum_k m_{t,k}\left(\epsilon_k - \epsilon_{\theta,k}\right)^2}{\sum_k m_{t,k}}\right],
\label{eq:maskedloss}
\end{equation}

so positions where power was zero contribute no gradient, and the spike at zero never enters the continuous density. During sampling, the zeros are drawn from the classifiers first, and the diffusion model generates values only for those positions where the draw is non-zero. The result is a genuine mixture with an exact spike at zero, rather than an approximation to one.

A third formulation is retained for comparison. It drops the classifier and instead rounds any draw below a threshold $\tau$ down to exactly zero, following the logic of a Tobit model \cite{tobin1958}. This respects the bound but represents the spike only indirectly by forcing the continuous variable to accumulate near a floor value.

\subsection{The denoising network}

The noise predicting network is a multilayer perceptron with 2 hidden layers of 64 units each and SiLU activations \cite{elfwing2018}. Its inputs consist of the noisy variable, the standardized conditioning vector, and an eight-dimensional sinusoidal encoding of the diffusion step, following the positional encoding style in \cite{vaswani2017}, which gives a total of 28 inputs and 6276 trainable parameters. Weights are initialized using the He scheme \cite{he2015}, and optimization is performed with Adam \cite{kingma2015}. The network is deliberately kept small, and it remains identical across the three diffusion formulations, so that any performance differences can be attributed to how the target is parameterized rather than to differences in model capacity. Forward and backward passes, along with the optimizer, are implemented directly in NumPy, and the entire model trains and samples on a single processor core in under a minute. The same architecture, transform, and training procedure are used without modification for both datasets described in Section~\ref{sec:data}.

\section{Data and setup}
\label{sec:data}

\subsection{Data}

The study uses the solar track of the GEFCom2014 competition \cite{hong2016}. It comprises 3 photovoltaic plants in Australia at hourly resolution, covering the period from 2 January 2012 to 31 December 2013, which yields 17,520 observations per plant. Power values are provided already normalized by plant capacity. The weather inputs are archived fields from the European Centre for Medium-Range Weather Forecasts and include surface solar radiation, surface thermal radiation, top of atmosphere solar radiation, precipitation, temperature at two meters, cloud cover, relative humidity, and surface pressure. The radiation and precipitation fields are accumulated totals that reset at 13:00 UTC, corresponding to local midnight, so they are converted to hourly increments prior to use.

Because these fields are forecasts rather than measurements, the weather information available over the forecast horizon carries the errors of a real prediction system. This is the main reason for choosing this dataset. The proportion of hours with output exactly at zero is 0.434, 0.451, and 0.431 for the three plants, respectively.

Records are arranged on a regular hourly grid. Gaps of up to four hours are filled by linear interpolation, while longer gaps are discarded entirely. All scaling statistics, along with the plant capacity and the standardization parameters for the transformed variable, are computed exclusively from the training data. The data are split chronologically, with the most recent fifteen percent of windows held out as the test set, leaving 2,626 test windows per plant. Neighboring windows overlap in seven of their eight history hours, so the training set is thinned by taking every third window. This reduces fitting time proportionally and sacrifices very little information. The test set is not thinned.

\subsection{A second dataset, from a different country and climate}
\label{sec:pvod-data}

The formulation is also evaluated on PVOD \cite{yao2021pvod}, which comprises 10 photovoltaic stations in Hebei province, China, each paired with numerical weather forecasts from the WRF model, issued once per day for the following one to two days. This again provides genuine forecasts rather than concurrent weather measurements, matching the setup used for the primary dataset. Records are originally at 15 minute resolution, but here they are aggregated to hourly, so that the history and horizon lengths of eight and four hours, along with the conditioning vector $\mathbf{C}_t$, remain unchanged from Section~\ref{sec:problem}. Two of the ten stations are excluded because they have only 100 and 152 days on record, compared to 253 to 348 days for the rest. The remaining eight stations span June 2018 to June 2019 and are placed on a regular hourly grid, following the same procedure as for GEFCom2014.

Three corrections are applied prior to use. The published capacity is given in kilowatts, while output is recorded in megawatts, so the published figure is divided by 1,000. At one station, this value is still exceeded, occurring in 4.1 percent of hourly readings and peaking at 28 percent above capacity, so that station's capacity is instead set to the observed maximum with a 5\% margin. Timestamps are recorded in Coordinated Universal Time while the stations are eight hours ahead, so the time-of-day component entering $\mathbf{C}_t$ is shifted accordingly. PVOD does not include a cloud cover field, so relative humidity is used in its place in $\mathbf{C}_t$. Capacity across the 8 stations ranges from 6.6 to 27.0 megawatts, and the share of hours with exactly zero output in the test period ranges from 0.378 to 0.433, comparable to the primary dataset. Each station's record is shorter than those in GEFCom2014, so training windows are not thinned here.

\subsection{Evaluation of forecasts}

Point accuracy is reported as root mean squared error (RMSE) and mean absolute error (MAE). For the distributions, the assessment follows the calibration and sharpness framework \cite{gneiting2007sharpness}. The continuous ranked probability score is computed from the samples using the standard ensemble estimator \cite{zamo2018}, and the Winkler interval score \cite{winkler1972} at the 90 percent level is reported alongside the actual coverage achieved. Both are proper scoring rules \cite{gneiting2007}.

Calibration is also assessed using the probability integral transform \cite{diebold1998}, in its randomized form, since both forecasts and observations have a spike at zero. Departure from uniformity is summarized by a Kolmogorov-Smirnov statistic. Sharpness is reported separately as the average width of the 90 percent interval because a forecast can be well calibrated yet carry little useful information.

Since the model predicts 4 hours jointly rather than one at a time, the univariate scores are supplemented by two multivariate measures: the energy score \cite{gneiting2008multivariate} and the variogram score of order one half \cite{scheuerer2015}. The latter is more sensitive to whether the dependence structure across successive hours has been captured. Skill is assessed relative to a climatological ensemble conditioned on time of day, which is a more demanding benchmark for solar power than a simple climatological mean. Differences between model pairs are tested using the Diebold-Mariano statistic \cite{diebold1995}, with a Newey-West variance estimator to account for correlation between overlapping forecast windows. Since the models involve randomness, the main comparisons are repeated over several initializations and reported with the resulting spread.

\subsection{Methods used for comparison}

Six probabilistic methods are evaluated. Among these, the proposed mixture model, its unbounded formulation, and the censored variant are included alongside four established techniques that do not rely on deep learning frameworks. The generalized logit-normal mixture from \cite{pinson2012} addresses the bound and spike in a manner similar to the proposed approach, but employs a Gaussian density on the transformed scale, with its mean and variance estimated via gradient boosting. Quantile regression forests \cite{meinshausen2006} construct
the conditional distribution by aggregating training responses that fall into the same terminal nodes. The analog ensemble \cite{alessandrini2015} identifies the 50 historical cases with forecast weather most aligned with the current scenario and uses observed outcomes from these cases as ensemble members. Ensemble model output statistics \cite{gneiting2005emos} adopt a censored Gaussian distribution \cite{thorarinsdottir2010}, where the center is calibrated through gradient boosting and the spread is determined by maximum likelihood.
Deterministic benchmarks such as persistence, linear regression, and gradient boosting \cite{friedman2001} are also included. All methods are assessed without zero-clipping, ensuring a fair comparison across the full range of outputs.

\section{Results}
\label{sec:results}

\subsection{A fault in the variance schedule}
\label{sec:schedule}

Published work applying diffusion models to energy data commonly uses a linear variance schedule with a few tens of steps, a setting inherited from image models. Under these settings, the forward process never actually reaches the distribution from which the sampler starts. With $S=50$, $\beta_1 = 10^{-4}$ and $\beta_S = 0.02$, the final value of $\bar{\alpha}_S$ is 0.603. In other words, the noisy variable still retains most of the original signal at the point where sampling begins from pure noise.

Table~\ref{tab:steps} shows the cost of this choice. Accuracy improves steadily as $\bar{\alpha}_S$ approaches zero and levels off around 100 steps. Table~\ref{tab:schedule} shows that the cosine schedule from \cite{nichol2021}, which drives $\bar{\alpha}_S$ to zero within 50 steps, achieves the same improvement at no additional sampling cost and also improves coverage.

\begin{figure}[t]
\centering
\includegraphics[width=\linewidth]{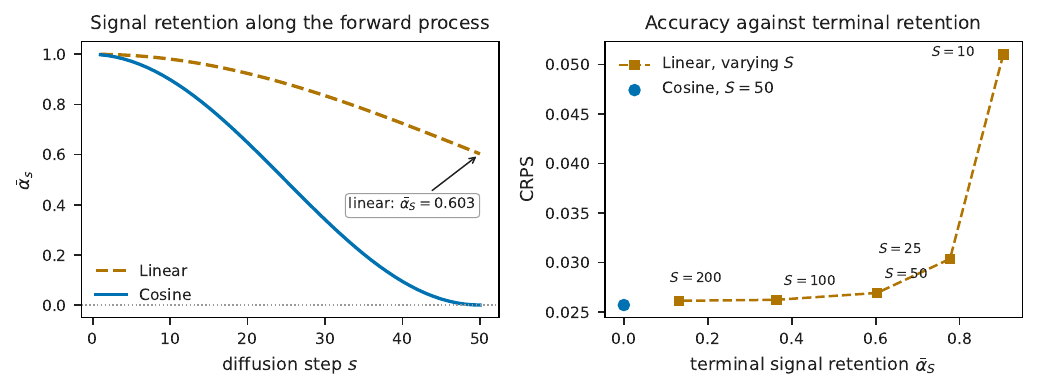}
\caption{Left panel: the amount of original signal remaining at each forward step, $\bar{\alpha}_s$, for the two variance schedules with $S=50$. The linear schedule terminates at 0.603 rather than reaching zero. Right panel: accuracy as a function of the final value $\bar{\alpha}_S$, with the linear schedule evaluated over several step counts and the cosine schedule included for reference. In both panels the linear schedule is shown in orange (dashed) and the cosine schedule in blue (solid).}
\label{fig:schedule}
\end{figure}

\begin{table}[t]
\centering
\caption{Number of diffusion steps, how much signal remains at the end of the forward process, and accuracy. Plant 1, mixture formulation, linear schedule.}
\label{tab:steps}
\begin{tabular}{cccc}
\toprule
Steps $S$ & $\bar{\alpha}_S$ & CRPS & Coverage \\
\midrule
10  & 0.904 & 0.05102 & 0.871 \\
25  & 0.777 & 0.03037 & 0.883 \\
50  & 0.603 & 0.02693 & 0.849 \\
100 & 0.364 & 0.02624 & 0.849 \\
200 & 0.132 & 0.02614 & 0.848 \\
\bottomrule
\end{tabular}
\end{table}

\begin{table}[t]
\centering
\caption{Shape of the variance schedule at $S=50$. Plant 1, mixture formulation.}
\label{tab:schedule}
\begin{tabular}{cccc}
\toprule
Schedule & $\bar{\alpha}_S$ & CRPS & Coverage \\
\midrule
Linear    & 0.603 & 0.02693 & 0.849 \\
Quadratic & 0.695 & 0.02737 & 0.869 \\
Cosine    & 0.000 & 0.02571 & 0.877 \\
\bottomrule
\end{tabular}
\end{table}

All results reported below use the cosine schedule with 50 steps for all three diffusion formulations, so that comparisons between them are on equal footing.

\subsection{Sensitivity to the remaining settings}

The constant $\varepsilon$ in \eqref{eq:logit} controls how far the transformed variable can stretch. Evaluating it at $10^{-5}$, $10^{-4}$, $10^{-3}$, $5\times10^{-3}$, $10^{-2}$ and $5\times10^{-2}$ yields continuous ranked probability scores of 0.02750, 0.02657, 0.02571, 0.02504, 0.02498 and 0.02493 at Plant 1. Larger values keep the transformed range narrower and improve accuracy, with little additional gain beyond $10^{-2}$, which is the value used throughout.

The threshold $\tau$ in the censored formulation behaves in a way worth noting on its own. Varying it from zero up to twenty times the smallest positive value in the record shifts the predicted share of zeros from 0.192 to 0.428, against an observed share of 0.375, while the continuous ranked probability score stays between 0.03806 and 0.03807. The score barely reacts to whether the spike at zero is represented correctly. Section~\ref{sec:discussion} returns to what this implies about the choice of evaluation measure.

\subsection{Probability mass outside the physical bound}

Table~\ref{tab:support} reports how much predictive probability falls outside the physically possible range. The unbounded formulation places between 0.266 and 0.323 of its samples below zero. Its fifth percentile is negative at 0.519, 0.518, and 0.538 of forecast times across the three plants, meaning that for most forecasts, its lower tail provides no useful information about how severe the outcome might be. Every other method examined, including all four established references, respects the bounds by construction. Among the deterministic references, gradient boosting never predicts a negative value because a tree ensemble cannot extrapolate below the range of its training targets, whereas linear regression does so in 0.256 of cases.

\begin{table}[t]
\centering
\caption{Share of predictive samples falling below zero, and share of forecast times whose fifth percentile is negative.}
\label{tab:support}
\small
\setlength{\tabcolsep}{4pt}
\begin{tabular}{lcccccc}
\toprule
& \multicolumn{3}{c}{Samples below zero} & \multicolumn{3}{c}{Fifth percentile below zero} \\
\cmidrule(lr){2-4}\cmidrule(lr){5-7}
Method & P1 & P2 & P3 & P1 & P2 & P3 \\
\midrule
Unbounded diffusion & 0.271 & 0.266 & 0.323 & 0.519 & 0.518 & 0.538 \\
Mixture (proposed)  & 0.000 & 0.000 & 0.000 & 0.000 & 0.000 & 0.000 \\
Logit normal mixture & 0.000 & 0.000 & 0.000 & 0.000 & 0.000 & 0.000 \\
Quantile regression forest & 0.000 & 0.000 & 0.000 & 0.000 & 0.000 & 0.000 \\
Analog ensemble & 0.000 & 0.000 & 0.000 & 0.000 & 0.000 & 0.000 \\
Censored normal EMOS & 0.000 & 0.000 & 0.000 & 0.000 & 0.000 & 0.000 \\
\bottomrule
\end{tabular}
\end{table}

\begin{figure}[t]
\centering
\includegraphics[width=\linewidth]{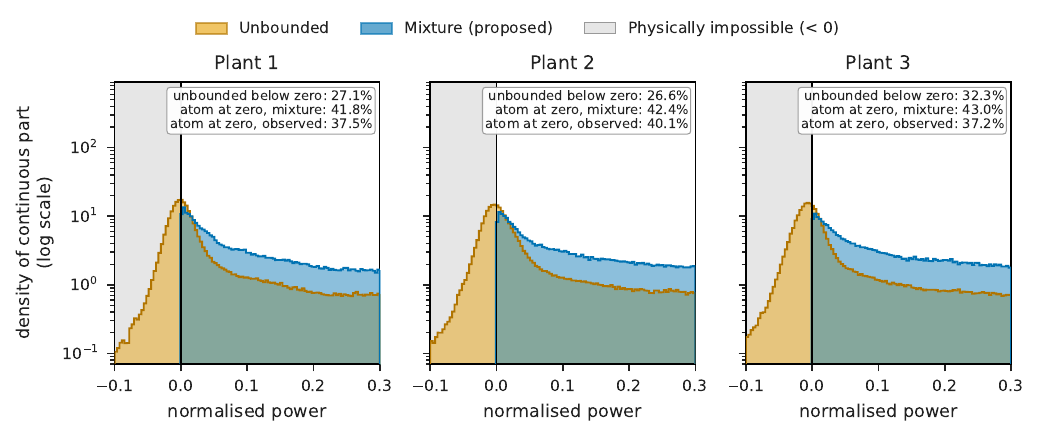}
\caption{Density of the strictly positive component of the predictive distribution near the lower boundary, shown on a logarithmic scale. Orange: unbounded formulation; blue: proposed mixture; the overlap of the two histograms appears dark grey-green. The grey area marks values that are physically impossible (below zero). The probability mass exactly at zero is given as a numeric value in the box of each panel, since a density cannot represent a spike. The unbounded formulation smears continuous probability across the boundary. The proposed mixture, by contrast, puts no mass there and tracks the observed proportion of zeros with high fidelity.}
\label{fig:support}
\end{figure}

\begin{figure}[t]
\centering
\includegraphics[width=\linewidth]{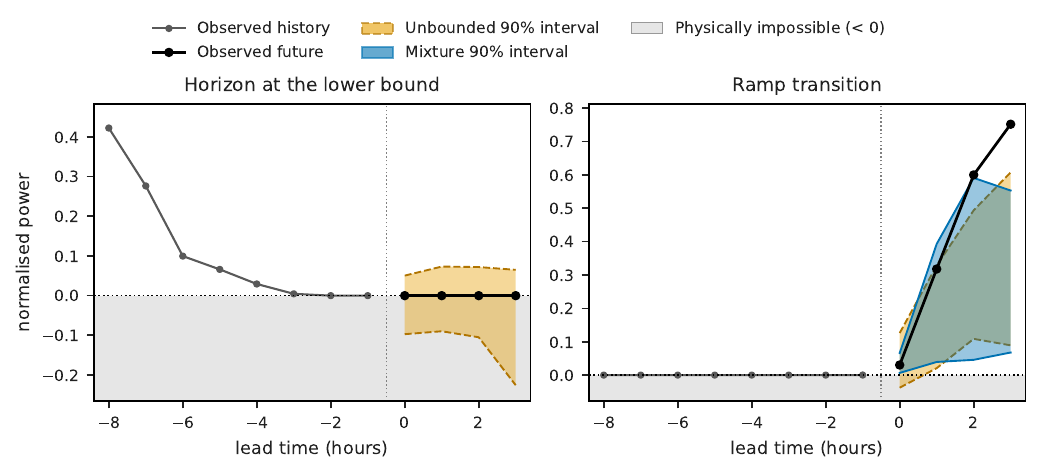}
\caption{Forecasts for two test windows at Plant 1. The left panel shows a horizon with observed power of zero across all hours. In that case, the unbounded interval extends well below zero, whereas the mixture collapses cleanly onto the bound. The right panel illustrates a period when output was climbing rapidly. Shaded bands are the 90\% predictive intervals of the unbounded formulation (orange, dashed outline) and of the mixture (blue, solid outline); the grey area marks negative, physically impossible values. Grey and black markers show the observed history and the observed future, respectively.}
\label{fig:windows}
\end{figure}

Fig.~\ref{fig:support} visualises the same result. The unbounded model spreads probability smoothly across zero and into the physically impossible region, whereas the proposed mixture places no mass there and reproduces the observed spike at zero closely. Fig.~\ref{fig:windows} illustrates the practical consequence for two individual forecasts.

\subsection{Accuracy and calibration}

Table~\ref{tab:main} presents the core comparison. The proposed mixture achieves the lowest continuous ranked probability score across all three plants. It outperforms the unbounded formulation by 11 to 14\% and beats the best among established methods by 13 to 20\%. The relative ranking of the other methods remains consistent from one plant to the next.

\begin{table}[t]
\centering
\caption{Continuous ranked probability score for each plant individually, along with the average across all three. Lower values indicate better performance.}
\label{tab:main}
\begin{tabular}{lcccc}
\toprule
Method & Plant 1 & Plant 2 & Plant 3 & Mean \\
\midrule
Mixture (proposed)         & \textbf{0.02498} & \textbf{0.03424} & \textbf{0.02784} & \textbf{0.02902} \\
Unbounded diffusion        & 0.02914 & 0.03698 & 0.03190 & 0.03267 \\
Logit normal mixture       & 0.03127 & 0.03778 & 0.03212 & 0.03372 \\
Quantile regression forest & 0.03089 & 0.03897 & 0.03411 & 0.03466 \\
Censored normal EMOS       & 0.03262 & 0.04136 & 0.03603 & 0.03667 \\
Analog ensemble            & 0.03913 & 0.04649 & 0.04047 & 0.04203 \\
\bottomrule
\end{tabular}
\end{table}

Decomposing the score by whether the observation fell exactly on the bound or above it reveals where the advantage comes from. In Table~\ref{tab:decomp}, the two methods that include an explicit spike at zero, namely the proposed mixture and the logit-normal mixture, are accurate at the bound to within roughly $10^{-5}$. The unbounded formulation, by contrast, records values between 0.00718 and 0.00903. The gap at the bound spans one to two orders of magnitude, and both explicit mixtures achieve it. This points to the treatment of the spike, rather than the choice of generative model for the continuous part, as the source of the improvement.

\begin{table}[t]
\centering
\caption{Continuous ranked probability score evaluated only on observations at the lower bound, along with the coverage achieved by the 90\% prediction interval. The nominal coverage level is 0.90.}
\label{tab:decomp}
\small
\setlength{\tabcolsep}{4pt}
\begin{tabular}{lcccccc}
\toprule
& \multicolumn{3}{c}{Score at the bound} & \multicolumn{3}{c}{Coverage} \\
\cmidrule(lr){2-4}\cmidrule(lr){5-7}
Method & P1 & P2 & P3 & P1 & P2 & P3 \\
\midrule
Mixture (proposed)         & 0.00002 & 0.00015 & 0.00002 & 0.871 & 0.866 & 0.881 \\
Unbounded diffusion        & 0.00718 & 0.00856 & 0.00903 & 0.884 & 0.831 & 0.870 \\
Logit normal mixture       & 0.00001 & 0.00018 & 0.00001 & 0.810 & 0.823 & 0.829 \\
Quantile regression forest & 0.00011 & 0.00026 & 0.00000 & 0.897 & 0.889 & 0.913 \\
Censored normal EMOS       & 0.00125 & 0.00163 & 0.00123 & 0.870 & 0.866 & 0.887 \\
Analog ensemble            & 0.00383 & 0.00324 & 0.00409 & 0.917 & 0.902 & 0.931 \\
\bottomrule
\end{tabular}
\end{table}

Coverage is the only metric where the diffusion-based formulations do not rank first. The quantile regression forest and the analog ensemble lie closest to the nominal level. Both rely on resampling, so their spread is derived directly from observed data rather than from a fitted parametric form, which appears to offer an advantage in this respect. The proposed mixture is slightly underdispersed, with coverage ranging from 0.866 to 0.881.

\subsection{Calibration of the whole distribution, and dependence between hours}

\begin{figure}[t]
\centering
\includegraphics[width=\linewidth]{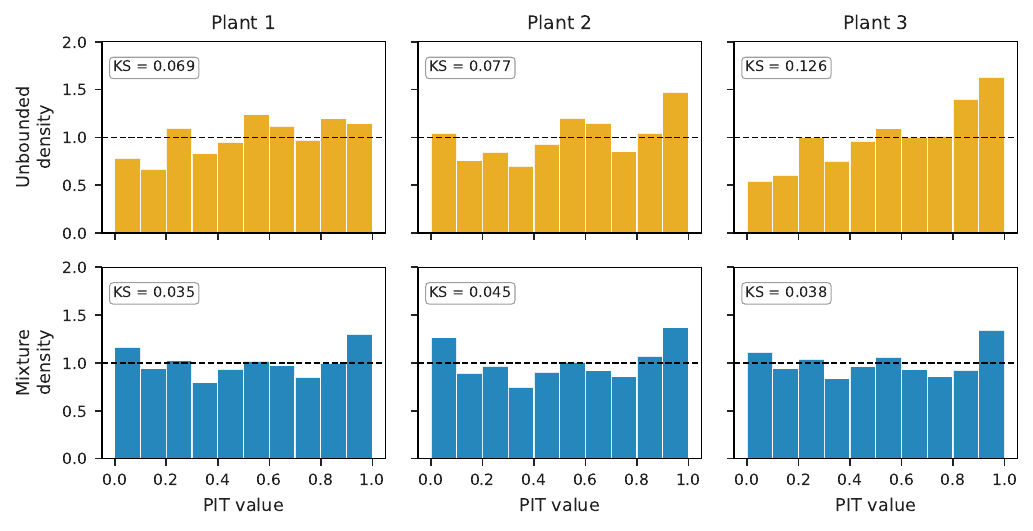}
\caption{Probability integral transform histograms for both formulations across the three plants. A flat histogram at a density of one, indicated by the dashed line, is the signature of a well calibrated forecast. Orange bars: unbounded formulation; blue bars: proposed mixture.}
\label{fig:pit}
\end{figure}

Table~\ref{tab:pitvs} presents the probability integral transform statistics alongside the two multivariate scores, and Fig.~\ref{fig:pit} displays the corresponding histograms. The proposed mixture improves the Kolmogorov-Smirnov statistic at every plant by a factor of two to three. The histograms reveal the pattern behind that improvement. The unbounded formulation shows a clear skew, whereas the mixture approaches the flat profile characteristic of good calibration. The variogram score drops by 41-48\%, suggesting a more accurate representation of how successive hours evolve together, while the energy score declines by 5-12\%. The larger reduction in the variogram score aligns with its higher sensitivity to dependence structure \cite{scheuerer2015}.

\begin{table}[t]
\centering
\caption{Kolmogorov-Smirnov statistic for the probability integral transform, along with the variogram score and energy score. Lower values indicate better performance in all columns.}
\label{tab:pitvs}
\small
\setlength{\tabcolsep}{4pt}
\begin{tabular}{lcccccc}
\toprule
& \multicolumn{2}{c}{PIT KS} & \multicolumn{2}{c}{Variogram} & \multicolumn{2}{c}{Energy} \\
\cmidrule(lr){2-3}\cmidrule(lr){4-5}\cmidrule(lr){6-7}
Plant & Mixture & Unbounded & Mixture & Unbounded & Mixture & Unbounded \\
\midrule
1 & 0.035 & 0.069 & 0.0948 & 0.1835 & 0.0617 & 0.0700 \\
2 & 0.043 & 0.077 & 0.1360 & 0.2300 & 0.0847 & 0.0894 \\
3 & 0.039 & 0.126 & 0.1054 & 0.1893 & 0.0684 & 0.0763 \\
\bottomrule
\end{tabular}
\end{table}

\subsection{Stability across random seeds and across time}

Repeated fits at Plant 2, where the two formulations come closest, give 0.03405 with a standard deviation of 0.00025 for the proposed mixture and 0.03661 with a standard deviation of 0.00035 for the unbounded formulation. A Welch test yields a p-value of $p = 0.0009$. Under the faulty schedule described in Section~\ref{sec:schedule}, the same comparison favored the unbounded formulation at $p = 0.009$. Conclusions drawn under those settings, therefore, do not hold once the schedule is corrected, which is worth bearing in mind when interpreting results reported elsewhere with similar configurations.

Table~\ref{tab:rolling} presents four folds at Plant 1, each trained on a progressively longer portion of the historical record. The proposed mixture achieves the lower score in every fold, by 15 to 19\%, and its coverage varies over a narrower range than that of the unbounded formulation.

\begin{table}[t]
\centering
\caption{Rolling origin evaluation at Plant 1 across four folds, each using an expanding training window and containing roughly 2\,626 test windows.}
\label{tab:rolling}
\begin{tabular}{lcccc}
\toprule
& \multicolumn{2}{c}{Mixture (proposed)} & \multicolumn{2}{c}{Unbounded diffusion} \\
\cmidrule(lr){2-3}\cmidrule(lr){4-5}
Fold & CRPS & Coverage & CRPS & Coverage \\
\midrule
1 & 0.02672 & 0.882 & 0.03229 & 0.918 \\
2 & 0.02392 & 0.872 & 0.02935 & 0.926 \\
3 & 0.02497 & 0.896 & 0.02918 & 0.854 \\
4 & 0.02481 & 0.872 & 0.02910 & 0.883 \\
\bottomrule
\end{tabular}
\end{table}

\subsection{An attention-based backbone}
\label{sec:csdi}
Section~\ref{sec:discussion} points out that the small network used throughout this study represents a deliberate limitation and that it remains unclear whether the aforementioned ranking would hold in an architecture based on attention or state-space layers. CSDI \cite{tashiro2021}, originally developed for time series imputation, offers a way to test the attention-based case. It is adapted here for forecasting by treating the archived weather fields as if they had been continuously observed at every hour in both the history and the horizon, and by masking only the power series over the four hours to be forecasted, which is consistent with its original imputation mechanism without modification. Its noise reduction network switches attention between time and conditioning channels within four residual blocks with 64 channels and eight heads, corresponding to a total of 413,585 parameters, about 66 times the 6,276 parameters of the small multilayer perceptron used elsewhere in this study. It is trained on a graphics processing unit rather than on the central processing unit, which is sufficient for all other experiments described here.

CSDI does not benefit from the three step approach used elsewhere to keep training within a CPU budget (Section~\ref{sec:data}); therefore, for the purposes of comparison in this section, the proposed mixture and the unrestricted formulation are both retrained on the same, unthinned training dataset to ensure a fair comparison. These figures, therefore, differ slightly from Table~\ref{tab:main} and are not directly comparable. Table~\ref{tab:csdi} shows the results. For systems 2 and 3, where three adjustments with different random starting values were performed for each method, the value corresponds to the average of the three results; system 1 was adjusted once.

\begin{table}[t]
\centering
\caption{Continuous ranked probability score and share of predictive samples below zero, all three methods refitted on the unthinned training set. CSDI figures for Plants 2 and 3 are the mean of three fits. The standard deviation across fits remained under 1\% of the mean in every case.}
\label{tab:csdi}
\begin{tabular}{lccc}
\toprule
& Plant 1 & Plant 2 & Plant 3 \\
\midrule
\multicolumn{4}{l}{\textit{Continuous ranked probability score}} \\
Mixture (proposed)  & 0.02209 & 0.03215 & 0.02838 \\
Unbounded diffusion & 0.02621 & 0.03409 & 0.03163 \\
CSDI                & \textbf{0.02208} & \textbf{0.03031} & \textbf{0.02568} \\
\midrule
\multicolumn{4}{l}{\textit{Share of samples below zero}} \\
Unbounded diffusion & 0.224 & 0.111 & 0.145 \\
CSDI                & 0.218 & 0.249 & 0.216 \\
\bottomrule
\end{tabular}
\end{table}

CSDI achieves the lowest score at all three plants, essentially tied with the proposed mixture at Plant 1 and ahead of it by 6 to 10 percent at Plants 2 and 3. The margin over the small unbounded network is even larger, ranging from 6 to 19\%. At Plant 1, the censored formulation, not shown in the table, scores lower still at 0.02167 under the same unthinned training; the ordering among the three diffusion formulations is therefore not fixed once the stride three shortcut is removed. This finding concerns the choice of formulation rather than CSDI and is set aside here. Repeating the fit three times at Plants 2 and 3 keeps CSDI's standard deviation below one percent of its mean, so the improvement over the proposed mixture there does not appear to be an artefact of random initialization.

The score restricted to the bounds tells a more complete story. Across the three plants and three seeds, CSDI's score at the bound stays within $5\times10^{-5}$ to $2\times10^{-4}$, falling in the same range as the two formulations that explicitly build in the spike (Table~\ref{tab:decomp}) and one to two orders of magnitude below the unbounded formulation there. It achieves this despite having no bound-respecting construction whatsoever: CSDI is, in the terms of Section~\ref{sec:method}, simply the unbounded formulation again, with a far larger and better trained network replacing the small multilayer perceptron. A network with enough capacity to learn the shape of the spike from data alone is evidently not the same as a network that respects the physical bounds on which it sits, and the two diverge here. The share of CSDI's predictive samples below zero, ranging from 0.218 to 0.249, is not only far from zero, but it also exceeds the small unbounded network's own share at Plants 2 and 3, by a factor of more than two at Plant 2. Attention and scale sharpen the density around the spike without reducing the portion that lies in physically impossible territory.

This is consistent with the interpretation, developed in Section~\ref{sec:discussion} around the censoring threshold, that the continuous ranked probability score is a blunt tool for assessing whether a bounded quantity's support has been respected. A score based on one-dimensional distributions rewards CSDI generously for the shape of its density near zero while barely registering that a fifth or more of its samples describe power that cannot exist. The result reported here is therefore best read as reinforcing the paper's central argument rather than complicating it: replacing the small network with a substantially larger, based on attention one narrows the gap in score, and in two of three cases closes it, but it does not address the fundamental reason the gap exists in the first place, which is a property of how the output is parameterised and not of how much capacity is available to learn it.

\subsection{Generalization to a second dataset}
\label{sec:pvod-results}

The comparison here is more limited than in Table~\ref{tab:main}. PVOD is used to compare the three diffusion formulations and a gradient boosted reference, rather than to repeat the full six method study, since fitting the four established methods used there was beyond the scope of this check.

Table~\ref{tab:pvod} reports the continuous ranked probability score at each of the eight stations, expressed as a fraction of that station's capacity so that units of very different sizes can be compared fairly. The unbounded formulation again places a substantial share of its predictive samples below zero, ranging from 0.111 to 0.299 depending on the station, while both formulations that include an explicit spike at zero place none at any station, exactly as observed on the primary dataset. That aspect of the result transfers cleanly to a different country, climate, and set of plants.

\begin{table}[t]
\centering
\caption{Continuous ranked probability score at each PVOD station, expressed as a fraction of that station's capacity, along with the capacity itself after the correction described in Section~\ref{sec:pvod-data}. Two of the ten stations are excluded, so the numbering is not consecutive. Lower values indicate better performance.}
\label{tab:pvod}
\begin{tabular}{lccccc}
\toprule
Station & Capacity (MW) & Unbounded & Censored & Mixture & Gradient boosting \\
\midrule
0 & 6.6  & 0.02437 & 0.02221 & 0.02607 & 0.03581 \\
1 & 20.0 & 0.03153 & 0.02674 & 0.03742 & 0.04363 \\
2 & 17.0 & 0.02755 & 0.02377 & 0.02557 & 0.04294 \\
4 & 27.0 & 0.03188 & 0.02887 & 0.03224 & 0.04840 \\
6 & 15.0 & 0.02826 & 0.02145 & 0.02202 & 0.03090 \\
7 & 20.0 & 0.02830 & 0.02397 & 0.02487 & 0.03796 \\
8 & 20.0 & 0.02639 & 0.02412 & \textbf{0.02308} & 0.03893 \\
9 & 20.0 & 0.01765 & 0.01828 & 0.01933 & 0.02614 \\
\midrule
Mean & -- & 0.02699 & 0.02368 & 0.02633 & 0.03809 \\
\bottomrule
\end{tabular}
\end{table}

Which of the two explicit spike formulations scores better does not transfer as cleanly as the bound result does. The proposed mixture achieves the lower score at only one of the eight stations. The censored formulation is lower at the rest, by 3 to 40\%. Averaged across the 8 stations, the proposed mixture still improves on the unbounded formulation by 2.4\%, but by far less than the 11 to 14\% seen on the primary dataset, and it trails the censored formulation, which improves on the unbounded formulation by 12\% here.

The classifier that supplies $\pi_0(\mathbf{C})$ is also the weaker of the two formulations at the bound throughout PVOD, whereas on GEFCom2014 the two were comparable to within a factor of two (Table~\ref{tab:decomp}). The gap is largest, by more than an order of magnitude, at the one station running closest to its capacity, 99.9\% against 57 to 95\% elsewhere. A gradient-boosted classifier of fixed depth may calibrate less well when there is little headroom between typical output and the ceiling, though this is a conjecture rather than something established here, and it does not explain why the proposed mixture wins outright at a different station where utilization is unremarkable.

The reading that fits both datasets is that the physical bound belongs in the formulation rather than in the network, which both spike-respecting formulations again confirm exactly at every one of the eight stations. Which specific way of building the spike in scores is best is a separate question, and the answer given here for GEFCom2014 does not carry over to PVOD.

\subsection{Trying to widen the intervals afterward}

Since the intervals come out slightly too narrow, a single scaling factor was fitted to widen them, following the approach of calibrated regression \cite{kuleshov2018}. The factor multiplies the distance of each sample from its window's median, leaves samples at zero unchanged, and clips anything that would exceed capacity, so that the spike at zero and both bounds are preserved.

Fitting the factor on the first half of the test period and applying it to the second overshoots at all three plants, pushing coverage to 0.925, 0.963, and 0.927, with a slightly worse score in each case. Coverage over the second half alone falls between 0.878 and 0.900, closer to nominal than over the whole period, indicating that the miscalibration is not stable over time and that a factor learned on one stretch does not transfer to another. Fitting the factor instead on data taken from the end of the training period, which is what an operational system could actually do, chooses no adjustment at two plants and a factor of 1.10 at Plant 2, where coverage improves from 0.866 to 0.888, and both scores improve as well. The procedure is safe, then, but it mostly does nothing, and the intervals remain somewhat too narrow.

\subsection{Determining the reserve size}

Suppose an operator uses the fifth percentile to size downward reserve, paying one unit per unit of reserve procured and five units per unit of shortfall. The resulting expected costs are 0.13844 against 0.13659 at Plant 1, 0.16548 against 0.17111 at Plant 2, and 0.16271 against 0.16229 at Plant 3, for the proposed mixture and the unbounded formulation, respectively. The costs are almost identical. The reason is straightforward: a negative reserve amount cannot be procured, so the calculation clips it at zero, and that clipping quietly repairs the unbounded model's output at no cost to the operator. Under this particular decision rule, the impossible probability does not matter much.

It matters once the clip is removed. Scored by pinball loss on the raw fifth percentile, the unbounded formulation is worse by 19.7, 11.4, and 20.2 percent across the three plants. Any decision that genuinely requires a lower quantile must therefore either discard the unbounded model's answer for most forecast times and replace it with zero, or use a quantile that is 11 to 20\% less accurate.

\section{Discussion}
\label{sec:discussion}

The problem documented here belongs to the formulation rather than to any particular implementation. It follows from taking a construction developed for image generation and applying it unchanged to a quantity with physical limits. Its size, between a quarter and a third of the predictive probability, shows that the omission is not a technicality. Every established method examined here respects the limits by construction, which places the fault specifically with the transfer of the diffusion formulation rather than with probabilistic solar forecasting in general.

The split in Table~\ref{tab:decomp} shows where the correction does its work. Both formulations that carry an explicit spike at zero score almost perfectly at the bound, which locates the effect in how the spike is represented and not in the generative model. The proposed mixture additionally gives the lowest score above the bound, and it is there that it separates from the parametric alternative.

The behavior of the censoring threshold says something about how these models should be judged. A setting that shifts the predicted share of zeros by more than a factor of two leaves the continuous ranked probability score unchanged to four significant figures. A score built from one-dimensional distributions is therefore a blunt instrument for the property at issue here, and conclusions about how bounded quantities are handled should not rest on it alone. This aligns with the advice to consider multiple scores before drawing conclusions \cite{scheuerer2015}.

Two limitations deserve emphasis. The first is that the 90 percent interval of the proposed formulation is still a little too narrow, and recalibration afterward does not reliably fix it, because the miscalibration shifts over time, and the version of the procedure that an operational system could actually use mostly does nothing. The resampling methods achieve better coverage, so combining an explicit spike at zero with a resampling treatment of the continuous part is a reasonable direction to try. The second is that the practical importance of impossible probability depends on what the forecast is used for. Rules that clip the lower quantile are unaffected by it, while rules that use the lower tail directly pay 11 to 20 percent for it.

The network used throughout is a small multilayer perceptron, held fixed across the diffusion formulations. That is a deliberate restriction rather than a recommendation. The comparison is about how the target variable is parameterized, and a larger network would blur the effect being measured. Section~\ref{sec:csdi} tests the attention-based case directly, with CSDI standing in for the unbounded formulation: a network sixty-six times larger narrows the gap in score, and in two of three cases closes it, while leaving the share of physically impossible samples unchanged or worse. Capacity and formulation are therefore separable, and the restriction to a small network does not appear to be what produces the gap reported here. Whether a structured state-space architecture behaves the same way remains open.

\section{Conclusion}
\label{sec:conclusion}

Conditional diffusion models applied to probabilistic forecasting of photovoltaic power have inherited a formulation that does not match the physics of what they predict. On 2 years of hourly data from 3 plants, conditioned on archived numerical weather predictions, this shows up as between 27 and 32 percent of predictive samples falling below zero, with the 5 percentile negative for more than half of all forecast times.

Splitting the distribution into a probability of being exactly zero and a diffusion model for the size of the output when it is positive, trained with a masked loss so that the zeros stay out of the continuous part, removes the problem at its source. The resulting mixture has the lowest continuous ranked probability score at all three plants, ahead of both the unbounded formulation and four established methods. It is accurate at the lower bound to within rounding, it improves calibration and the variogram score at every plant, and it keeps its advantage across four rolling origin folds. Along the way, a study of the model settings identified a variance schedule that stops adding noise before the signal is gone, and correcting it reverses which of the two formulations appears better.

Testing the same formulation on PVOD, ten Chinese photovoltaic stations at 15 minute resolution aggregated to hourly, reproduces the physical-bound result exactly: every explicit spike formulation places no probability outside the bounds at any of the eight stations retained, while the unbounded formulation again does not. Which explicit-spike formulation scores better, however, does not transfer, and the simpler censored formulation beats the proposed mixture at seven of the eight stations, though the proposed mixture still improves on the unbounded formulation on average. The central claim of this paper, that the physical bound belongs in the formulation rather than in a clip applied afterwards, holds on both datasets. The finer claim, that an explicit classifier for the spike is the better way of doing so, does not, and appears to depend on the data at hand.

A network based on attention, tested in Section~\ref{sec:csdi}, narrows the gap in score without closing the gap in physical validity, which suggests capacity is not a substitute for the formulation proposed here. 

Future work will aim to correct the intervals, which remain somewhat too narrow and are resistant to repair by recalibration. It will also investigate why an explicit classifier for the spike performs better on certain datasets than on others, extend the analysis to a wider range of installations and climatic conditions, and determine whether a structured state-space network behaves similarly to the one based on attention that was examined here.

\section*{Data and code availability}

The primary dataset is the publicly available solar track of the GEFCom2014 competition \cite{hong2016}, the second dataset is PVOD \cite{yao2021pvod}, also publicly available. Code reproducing every result reported here is available from the author.

\bibliographystyle{elsarticle-num}
\bibliography{refs}

\end{document}